\documentclass[aps,pra,twocolumn,superscriptaddress,nofootinbib,floatfix,longbibliography]{revtex4-2}

\usepackage[T1]{fontenc}
\usepackage{lmodern}
\usepackage{amsmath,amssymb,amsthm,bm}
\usepackage{graphicx}
\usepackage{booktabs}
\usepackage{xcolor}
\usepackage{xurl}
\usepackage[colorlinks=true,linkcolor=blue!50!black,citecolor=blue!50!black,urlcolor=blue!50!black]{hyperref}

\newtheorem{proposition}{Proposition}
\newtheorem{definition}{Definition}

\newcommand{\Sop}{S_{\mathrm{op}}}
\newcommand{\ket}[1]{\lvert #1\rangle}
\newcommand{\GW}{G_{W}}

\hypersetup{pdftitle={Bond waists: excising obfuscated identity blocks from peaked circuits by two-sided matrix-product-operator absorption},pdfauthor={Alexey Galda, Bob Wold}}
\begin{document}

\title{Bond waists: excising obfuscated identity blocks from peaked circuits\\ by two-sided matrix-product-operator absorption}

\author{Alexey Galda}
\affiliation{Quantum Advantage LLC}
\author{Bob Wold}
\affiliation{qBitTensor Labs}
\affiliation{Quantum Rings Inc., Broomfield, CO, USA}

\date{\today}

\begin{abstract}
Peaked circuits are proposed as verifiable tests of quantum advantage: the designer knows the most likely output, which a quantum processor can find efficiently and a classical computer is believed unable to. BlueQubit's heuristic peaked circuits target noisy hardware. They take their peak from a shallow trained circuit, which on its own is classically tractable, and their depth from an inserted identity $U^\dagger U$ disguised by hidden wire relabellings, angle sweeping and gate masking. Two-sided matrix-product-operator (MPO) absorption with greedy unswapping cancels one such identity when it is started at the identity's centre, but a single starting point is not expected to serve several identity blocks. We find that two-sided absorption of a block can pass through short-lived bond waists. At a waist the absorbed operator, in the wire order chosen by unswapping, is a wire permutation times gates on a few qubits. Because unswapping only relabels SWAP layers, the waist can be written back as gates, which gives a shorter circuit with the same output distribution. The block's permutation and a gate set covering it are read from the operator. Only the starting cut and hunt region come from a gate-level estimate. On one 48-qubit circuit with two identity blocks, after a gate-level step that removes inserted CZ couples, a waist of bond dimension 2 replaces 554 of 1294 two-qubit gates by 42 few-qubit factors, 37 of them single-qubit, and standard absorption then cancels the remaining block and returns the peak. An implementation, run without human intervention in the open Hardening Quantum Proof challenge, recovered the peak in each of three blind evaluations on withheld circuits of this class. Circuits of this class can be broken by this attack. Hardened peaked circuits are not ruled out, but future designs will need to account for bond-waist excision.
\end{abstract}

\maketitle

\section{Introduction}
\label{sec:intro}

A convincing test of quantum advantage needs a task that is hard to simulate classically, feasible on present noisy processors~\cite{preskill2018nisq}, and easy to verify classically~\cite{aaronson2024peaked}; in practice it must also scale with the hardware. Several candidates have been demonstrated, by sampling from random circuits~\cite{arute2019supremacy} or from linear-optical networks~\cite{zhong2020advantage} and by estimating many-body observables~\cite{kim2023utility} or out-of-time-ordered correlators~\cite{google2025echoes,gharibyan2026otoc}, and several have been narrowed or overturned as classical algorithms and hardware improved~\cite{pan2022sycamore,wold2025sycamore,oh2024gbs,tindall2024kicked,begusic2024converged}.

Peaked circuits are among the most recent candidates, designed to meet the verification and scaling conditions. A circuit $C$ on $n$ qubits is $\delta$-peaked if $\max_s|\langle s|C|0^n\rangle|^2\ge\delta$~\cite{aaronson2024peaked}. The circuit's designer knows the peak $s$ and can check a quantum device by counting how often $s$ appears among $O(1/\delta)$ samples. If finding $s$ from the circuit description is classically hard, this gives a verifiable test of quantum advantage~\cite{aaronson2024peaked,zhang2025complexity}. Hardness is the delicate part. Constant-depth peaked circuits are classically simulable in quasi-polynomial time~\cite{bravyi2024peakedshallow}, and training a deep circuit to be peaked requires simulating it~\cite{gharibyan2025heuristic}. Other constructions are discussed in Ref.~\cite{udalov2025quasirandom}. Meeting all four conditions at once is likely to take several rounds of construction and attack.

Heuristic quantum-advantage peaked (HQAP) circuits from BlueQubit~\cite{gharibyan2025heuristic} resolve the tension between trainability and hardness by construction. A shallow circuit $R\triangleright P$ ($R$ first) is trained to be peaked, and an identity $U\triangleright U^\dagger$ built from a deep random circuit $U$ is inserted between $R$ and $P$. Three transformations then disguise the identity. \emph{Swap transformations} relabel wires, so that $U^\dagger$ meets $U$ only up to a hidden permutation. \emph{Sweeping} retrains patches of the circuit so that the angles of mirror partners drift apart. \emph{Masking} replaces patches by trained circuits with a different gate structure. The result has the depth of $U$ and the peak of $R\triangleright P$. Instances with 56 qubits and about 2000 two-qubit gates were run on a trapped-ion processor at peak weight $\delta\approx0.1$, against extrapolated classical costs of years~\cite{gharibyan2025heuristic}. The hardness claim therefore rests on the disguise. Deciding whether a circuit is close to the identity is QMA-complete in the worst case~\cite{janzing2003identity}, even for short circuits~\cite{ji2009nonidentity}, but these are structured instances.

That hardness claim is empirical, and it is tested by attack. The HQAP authors published their circuits as an open challenge~\cite[Sec.~7]{gharibyan2025heuristic}, and the Hardening Quantum Proof challenge of the Enigma platform~\cite{hqpChallenge} made the invitation a standing one. The designers generate the hardened circuits and publish samples. Submitted attack programs are run without human intervention on instances generated in advance by the designers and withheld from participants, and graded against peaks that participants never see. The attack reported here was evaluated in that setting (Sec.~\ref{sec:b48}).

Two families of attack have emerged. \emph{Gate-level} attacks read the disguised structure from the gate list: they match angles and mirrored gate positions to infer the hidden permutation, or rewrite the circuit in a calculus that exposes cancellations~\cite{duncan2020graph}. Sweeping and masking were designed against them~\cite{gharibyan2025heuristic}. \emph{Operator-level} attacks absorb the circuit into a matrix-product operator (MPO)~\cite{vidal2003efficient,schollwoeck2011dmrg} from a point near the centre of $U\triangleright U^\dagger$, alternating between the two halves so that the product stays close to the identity. This is the alternating scheme of quantum-circuit equivalence checking~\cite{burgholzer2021advanced}. The HQAP authors tested this ``middle MPO'' attack and reported that the combination of sweeping, masking and permutations had prevented it from compressing their circuits~\cite[Sec.~4.5]{gharibyan2025heuristic}. In a fixed chain order a hidden permutation carries large operator entanglement, so the MPO stays small only if its wire order follows the permutation. Kremer and Dupuis achieved this with \emph{unswapping}~\cite{kremer2026peaked}. Whenever the bond dimension grows, layers of SWAPs that lower it are moved out of the MPO into the part of the circuit not yet absorbed, so the hidden permutation is absorbed into the wire order without ever being identified. The 56-qubit, 1917-gate HQAP challenge circuit (P9 below)~\cite{gharibyan2025heuristic,qat106} was solved this way in about an hour on one GPU~\cite{kremer2026peaked,qat106}.

Unswapping keeps the MPO small because the two absorption fronts meet mirror partners in step: a gate absorbed on one side is soon cancelled by its partner arriving from the other. Later constructions insert \emph{several} identity blocks~\cite{enigmaHQP}. Absorption started at the centre of one block meets every other block from one side only. The MPO must then hold the first half of that block before any of its inverse arrives, and the operator entanglement of a deep random circuit grows with its depth~\cite{jonay2018coarse,zhou2020limits}. We ask whether identity blocks can be removed one at a time at the operator level, so that the single-block method applies to what remains. We find that one block can. Absorbing a block can pass through a checkpoint at which the operator is a wire permutation times few-qubit gates, and that checkpoint can be rewritten as a shorter circuit.

Our contributions are as follows.
\begin{enumerate}
\item \emph{Bond waists and excision} (Sec.~\ref{sec:theory}). Two-sided absorption of an identity block can pass through checkpoints at which, in the wire order selected by unswapping, the MPO is a tensor product of few-qubit factors. Because unswapping only relabels SWAP layers, such a checkpoint can be rewritten as a shorter circuit with the same output on $\ket{0^n}$. Given a waist, the rewrite is exact, but waists themselves appear only up to truncation.
\item \emph{Two-block circuits at 48 qubits} (Sec.~\ref{sec:results}). One block is excised at a waist, and standard two-sided absorption then cancels the other and returns the peak. The permutation of the excised block is read from the operator. An implementation recovered the peak in three blind evaluations.
\end{enumerate}
The limitations we found are collected in Sec.~\ref{sec:discussion}.

\begin{figure*}[t]
\centering
\includegraphics[width=0.95\textwidth]{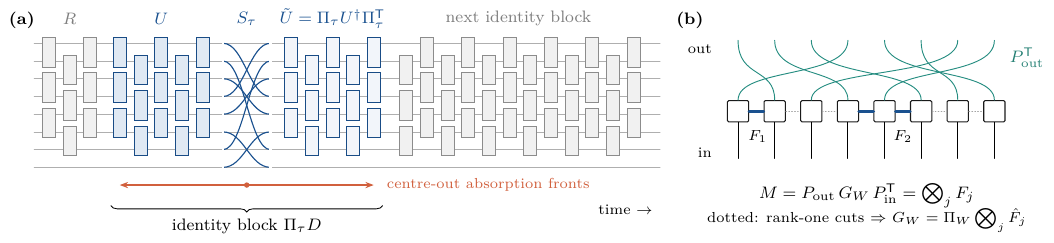}
\caption{The waist mechanism. (a) An identity block in disguise: a brickwork $U$, a SWAP network realising a permutation $\tau$, and the mirrored brickwork $\tilde U$ on relabelled wires, so that the block equals $\Pi_\tau D$ with a small residual $D$. Absorption into one MPO starts at the block centre, and both fronts move outward. (b) The MPO when the absorbed gates cover the block. In the wire order chosen by unswapping, most chain cuts have operator Schmidt rank one (dotted), so the operator is a product of factors $F_j$ on a few sites each; its output legs carry the permutation.}
\label{fig:schematic}
\end{figure*}

\section{Setting}
\label{sec:setting}

\paragraph*{Circuits and identity blocks.}
We merge every maximal run of gates acting on the same pair of qubits, including the single-qubit gates on those qubits within the run, into one two-qubit gate and write $C=g_N\cdots g_1$ ($g_1$ acts first) on $\ket{0^n}$. ``Gate'' below means such a \emph{consolidated} two-qubit gate. A set $W$ of gates is \emph{convex} if every gate on a dependency path between two gates of $W$ is also in $W$. Then $C=C_{>}\,\GW\,C_{<}$, where $\GW$ is the product of the gates of $W$ in any order that the dependencies allow, and $C_{<}$, $C_{>}$ are products of the remaining gates. With swap transformations the inserted identity becomes $\tilde U\,S_\tau\,U$, where $S_\tau$ is a SWAP network realising a permutation $\tau$ of the wires and $\tilde U=\Pi_\tau U^\dagger\Pi_\tau^{\mathsf T}$, with $\Pi_\tau$ the permutation matrix of $\tau$, is the inverse of $U$ acting on relabelled wires. The product is exactly the permutation matrix $\Pi_\tau$. Sweeping and masking are trained to a small but nonzero loss~\cite{gharibyan2025heuristic}, so the block is $\Pi_\tau D$ with a residual $D$ close to, but not equal to, the identity. We call it an \emph{identity block} (Fig.~\ref{fig:schematic}) and number the blocks of a circuit $0,1,\dots$ in circuit order.

\paragraph*{Two-sided absorption.}
Following Ref.~\cite{kremer2026peaked} (our implementation is described in Appendix~\ref{app:engine}), absorption starts from a \emph{starting cut} $c$, a position in the gate list. The gates of a \emph{hunt region} around $c$ are split into the halves before and after $c$, each half is routed onto a chain of qubits with SABRE~\cite{li2019sabre}, and a central MPO $M$ tries the innermost unabsorbed layer of each half and keeps the smaller result. Each front absorbs whole layers from the cut outwards, so the absorbed gates form a convex set $W$, and the product $G_H$ of the hunt region satisfies
\begin{equation}
G_H \cong R_{\mathrm{pend}}\, M\, L_{\mathrm{pend}} .
\label{eq:checkpoint}
\end{equation}
Here $L_{\mathrm{pend}}$ and $R_{\mathrm{pend}}$ are the \emph{pending} routed layers of the hunt region, before and after $W$, and $\cong$ is equality up to the wire relabelling recorded by routing. The MPO, the pending layers and the relabelling together form a \emph{checkpoint}. After each absorption $M$ is truncated: the smallest singular values whose squares sum to less than a fraction $\epsilon$ (the cutoff) of the total are discarded. When the number of elements of $M$ exceeds a threshold, an \emph{unswap cycle} tries layers of SWAPs on all even or all odd neighbouring pairs of the chain, on either side, keeps those that lower the bond dimension, and moves them into the adjacent pending layers, which are relabelled and re-routed. SABRE's random choices are fixed by a \emph{routing seed}.

\paragraph*{Wire order.}
Routing only inserts SWAPs, and an accepted unswap layer $S$ replaces $M$ by $SM$ and $R_{\mathrm{pend}}$ by $R_{\mathrm{pend}}S^{-1}$ (likewise on the input side). No step puts any other operator into $M$ or changes Eq.~\eqref{eq:checkpoint}. By induction over these steps, in exact arithmetic
\begin{equation}
M=P_{\mathrm{out}}\,\GW\,P_{\mathrm{in}}^{\mathsf T}
\label{eq:frame}
\end{equation}
for permutation matrices $P_{\mathrm{in}}$ and $P_{\mathrm{out}}$ that record which wire sits at which chain site on the input and output sides. This relation is implicit in Ref.~\cite{kremer2026peaked}, and the rest of the paper uses it. The \emph{content} of $M$ is $\GW$, but how entangled $M$ looks across chain cuts depends on the wire order $(P_{\mathrm{in}},P_{\mathrm{out}})$. Here the order is a permutation chosen by the absorption itself.

\paragraph*{Bond dimension and operator entanglement.}
The bond dimension $\chi$ of $M$, the largest operator Schmidt rank over its chain cuts, sets the cost of absorption, and we quote it for every checkpoint. It is coarse, because one entangled cut hides how many others have become simple. We therefore also use the operator entanglement summed over cuts. For cut $\ell$ with operator Schmidt coefficients $s_i$ and weights $p^{(\ell)}_i=s_i^2/\sum_js_j^2$, let $S_\ell=-\sum_ip^{(\ell)}_i\log_2p^{(\ell)}_i$~\cite{zanardi2001entangling,prosen2007operator} and $\Sop=\sum_{\ell=1}^{n-1}S_\ell$. A single controlled-Z (CZ) gate between chain sites $a<b$ contributes one bit to each of the $b-a$ cuts it spans~\cite{nielsen2003operator}. For overlapping gates $\Sop$ is not additive.

\paragraph*{Readout and grading.}
Absorption stops when 100 gates remain, as in the reference implementation~\cite{kremer2026peaked,kremer2026code} (30 in one run below). The stopped MPO and the pending layers are converted to a matrix-product state and read out by beam search, which returns candidate bitstrings with relative weights $w_1\ge w_2\ge\dots$. We report the ratio $w_1/w_2$, which measures how clearly the best candidate stands out. A circuit is \emph{solved} when the top candidate equals the known peak. This is checked after the run by comparing the SHA-256 hash of the top candidate, in either bit order, with that of the peak.

\section{Waists and excision}
\label{sec:theory}

\begin{definition}[Waist]
A checkpoint is a \emph{$k$-waist} if $M$ has operator Schmidt rank one on enough chain cuts that every maximal run of sites without a rank-one cut has at most $k$ sites.
\end{definition}

A $k$-waist is a tensor product $M=\bigotimes_jF_j$ of \emph{factors} $F_j$ on at most $k$ sites each. By Eq.~\eqref{eq:frame},
\begin{equation}
\GW=P_{\mathrm{out}}^{\mathsf T}\Big(\bigotimes_jF_j\Big)P_{\mathrm{in}}=\Pi_W\bigotimes_j\hat F_j ,
\label{eq:factorised}
\end{equation}
with $\Pi_W=P_{\mathrm{out}}^{\mathsf T}P_{\mathrm{in}}$ and $\hat F_j=P_{\mathrm{in}}^{\mathsf T}F_jP_{\mathrm{in}}$, the factor $F_j$ carried back to the circuit's qubits, each acting on at most $k$ qubits. A waist therefore certifies that the absorbed gates multiply to a wire permutation times few-qubit gates. The absorbed set that contains the block, and its permutation, are read off the waist and are not inputs.

\paragraph*{When a waist exists.}
Suppose $W$ contains a whole identity block, $\GW=E_R\,\Pi_\tau D\,E_L$, where $E_L$ and $E_R$ are the absorbed gates before and after the block. If $(\Pi_\tau^{\mathsf T}E_R\Pi_\tau)\,D\,E_L$ is a tensor product of gates on at most $k$ qubits each, then $\GW=\Pi_\tau\bigotimes_j\hat F_j$. In the wire order that places each $\hat F_j$ on a contiguous segment, with $P_{\mathrm{out}}=P_{\mathrm{in}}\Pi_\tau^{\mathsf T}$, the MPO is a $k$-waist whose bond dimension is the largest bond dimension inside any factor (2 for a controlled-phase gate~\cite{nielsen2003operator}). The condition is strong. Overlapping few-qubit gates do not form a tensor product, and lossy sweeping or masking leaves a residual of full Schmidt rank with small weights. Waists therefore exist only up to truncation, and that is how they appear in practice: ``rank one'' below means bond dimension one in the stored, truncated MPO. Nor is a waist guaranteed to be found. Unswapping lowers the bond dimension greedily, one layer at a time, and whether it reaches such a wire order is an empirical question. A waist is also short-lived (Sec.~\ref{sec:b48}), so all low-$\chi$ checkpoints are kept.

\begin{proposition}[Excision]
\label{prop:reduced}
Let a $k$-waist checkpoint of $C$ be given, in exact arithmetic. Form the sequence $L_{\mathrm{pend}}$, then the factors $F_j$, then $R_{\mathrm{pend}}$, and walk it backwards from the output with a wire-to-qubit map initialised by the output wire order. A SWAP exchanges two entries of the map, a gate is emitted on the qubits its wires map to, and a factor is emitted on the qubits its output wires map to, which its input wires inherit. Prepend the gates that precede the hunt region, relabelled through the final map, and append those that follow it. The resulting \emph{reduced circuit} satisfies $C_{\mathrm{red}}=C\,\Pi$ for a permutation $\Pi$, hence $C_{\mathrm{red}}\ket{0^n}=C\ket{0^n}$.
\end{proposition}
\begin{proof}
The walk replaces every SWAP by a relabelling, so the hunt region becomes its rewritten gates, preceded in time by a permutation at its input. Moving that permutation through the preceding gates relabels them and leaves it at the input of the circuit. Anchoring the map at the output keeps the measured labels. By Eq.~\eqref{eq:factorised} the factors reproduce $\GW$, and $\ket{0^n}$ is invariant under qubit permutations.
\end{proof}

The construction uses neither $\tau$ nor the block boundaries, and it checks itself as it runs. Every pending gate must match an original gate up to phase, the number of absorbed gates must equal the absorption code's count, and the factors must reassemble $M$. On 12-qubit test circuits, one of which contains an identity block, dense complex128 unitaries of $C_{\mathrm{red}}$ and $C$ agree up to a permutation and entrywise phases to $3\times10^{-12}$ through 12 unswap cycles, a necessary condition for $C_{\mathrm{red}}=C\Pi$.

\paragraph*{Truncation.}
In practice the proposition is applied to a truncated MPO. The square root of the discarded weight estimates the relative Frobenius-norm error of each truncation. At $\epsilon=10^{-4}$ the summed estimate exceeds one after about a hundred truncations. Nor does it cover the projection of each factor onto the nearest unitary~\cite{higham1986polar} or the program's approximate gate synthesis. An excision is judged by the peak it yields.

\paragraph*{The procedure.}
We excise a block in five steps.
\begin{enumerate}
\item \emph{Remove inserted couples} where the instances contain them (Sec.~\ref{sec:b48}).
\item \emph{Estimate the block centres.} A gate-level \emph{structure finder} pairs mutually inverse single-qubit gates, infers a permutation for each block, and pairs CZs in mirrored positions under it. The centre estimate $\hat c$ of a block is the mean midpoint of those CZ pairs. If the finder fails, a rule based on gate density is used instead. This step only decides where absorption starts and how far the hunt region extends. Nothing else from it is passed on. The absorbed set that contains the block, and its permutation, are read from the waist.
\item \emph{Hunt.} A \emph{hunt} is an absorption run that keeps every checkpoint with $\chi\le16$; it stops when $\chi$ reaches half its cap of 4096, progress stalls, or a time limit is reached. It starts at $c=\hat c+o$, with the offset $o$ taken in turn from a fixed ladder that begins with $o=+3,+4$ on block~0 (Sec.~\ref{sec:cut}). The hunt region runs from the start of the circuit to 48 gates past the first mirror pair of the next block.
\item \emph{Accept a waist.} Kept checkpoints are factorised. A kept checkpoint is \emph{accepted} if its largest factor has at most $k_{\max}=5$ sites and it has absorbed at least 15\% of the circuit's gates. The size limit is needed because each factor is later written as gates, and that cost grows quickly with its size. The minimum absorbed fraction excludes early checkpoints that are small only because little has been absorbed. Of the accepted checkpoints, the deepest (up to 40) are reduced, and the one whose reduced circuit has the fewest two-qubit gates is used. If none is accepted, or the solve stalls or ends with $w_1/w_2<5$, the next reduced candidate, then the next offset, is tried.
\item \emph{Excise and solve.} Proposition~\ref{prop:reduced} gives the reduced circuit, which contains one identity block fewer. The last block is cancelled by two-sided absorption from starts at its centre and $\pm4$ gates, keeping the leading run, and the result is read out.
\end{enumerate}

\section{Results}
\label{sec:results}

\begin{table}[t]
\caption{The two instances. $n$: qubits. Two-qubit gates as published, and after consolidation (Sec.~\ref{sec:setting}) and removal of the inserted couples (Sec.~\ref{sec:b48}). Blocks: number of identity blocks.}
\label{tab:instances}
\begin{ruledtabular}
\begin{tabular}{lccccl}
 & & \multicolumn{2}{c}{two-qubit gates} & & \\
instance & $n$ & published & consolidated & blocks & source \\
\hline
A & 48 & 1434 & 1270 & 2 & d3\_s1~\cite{enigmaHQP} \\
B & 48 & 1435 & 1294 & 2 & d3\_s2~\cite{enigmaHQP} \\
\end{tabular}
\end{ruledtabular}
\end{table}

\begin{figure*}[t]
\centering
\includegraphics[width=0.95\textwidth]{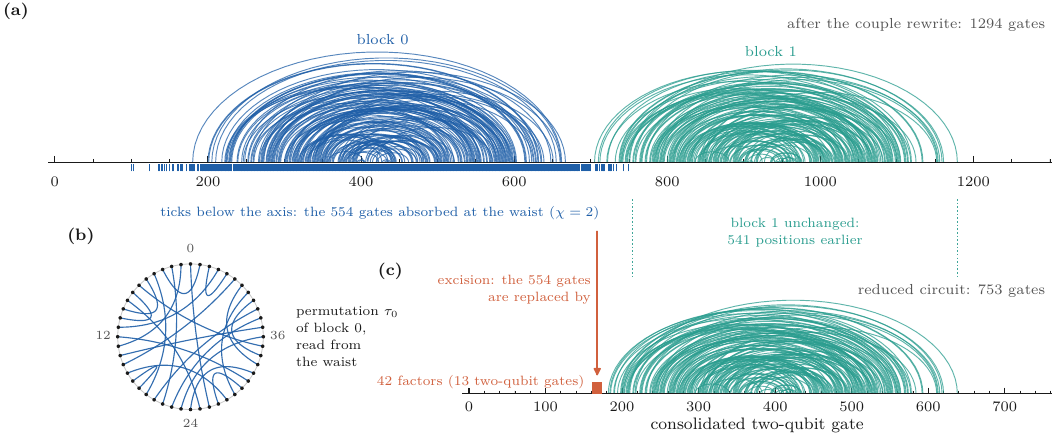}
\caption{Instance B before and after excision. (a) The circuit after couple removal (1294 gates). Pairs of CZs in mirrored positions across a block centre are joined by arcs: block~0 blue, block~1 green. Ticks below the axis mark the 554 gates absorbed at the waist. They contain both ends of all 156 block-0 pairs and no end of a block-1 pair. Gates are numbered in the order used by the absorption code. (b) The permutation $\tau_0$ of block~0 on the 48 wires, read from the waist. (c) The reduced circuit (753 gates), on the same scale and aligned with block~1 of (a). The absorbed gates are replaced by 42 factors (orange; 13 two-qubit gates); block~1's CZ pairs are untouched. The arrow marks the excision; the dotted lines show that block~1 keeps its gates, shifted by 541 positions beyond the hunt region.}
\label{fig:circuit}
\end{figure*}

\subsection{Two identity blocks at 48 qubits}
\label{sec:b48}

\paragraph*{Instances.}
Instances A and B are the two public difficulty-3 sample circuits of the Hardening Quantum Proof challenge~\cite{enigmaHQP} (Table~\ref{tab:instances}). Each has two identity blocks, a few dozen inserted couples (described below), and many gates that the structure finder leaves unpaired (over a third of each block's gates). Figure~\ref{fig:circuit}(a) shows B. We fixed every tunable parameter of the procedure on these two instances (the cutoff and the centre estimate also on P9).

\paragraph*{Inserted couples.}
A and B contain a disguise beyond those of Sec.~\ref{sec:intro}. Pairs of CZ gates are inserted on the same two qubits, with only single-qubit gates and CZs to other qubits acting on those two qubits between them. If each of these single-qubit gates, written as a U3 gate, had polar angle $\theta\in\{0,\pi\}$, that is, if it were diagonal or anti-diagonal, the two CZs would reduce to single-qubit gates. The generator detunes the angles slightly, so the cancellation is neither exact nor visible in the circuit file. Each such \emph{couple} adds two entangling gates that belong to no mirror pair. We remove a couple when every polar angle between its two CZs lies within 0.10\,rad of $0$ or $\pi$, by setting those polar angles to the nearer value and replacing both CZs by the single-qubit gates they reduce to. The rewrite is approximate, since it moves angles by up to 0.10\,rad. On both instances the displacements show an empty band between 0.10 and 0.27\,rad, so the inserted couples (45 in B, 56 in A) separate cleanly from accidental ones, and the rewritten circuits are solved to the known peak below. Without the rewrite, hunts on A stopped progressing after 131--212 gates.

\begin{figure*}[t]
\centering
\includegraphics[width=0.9\textwidth]{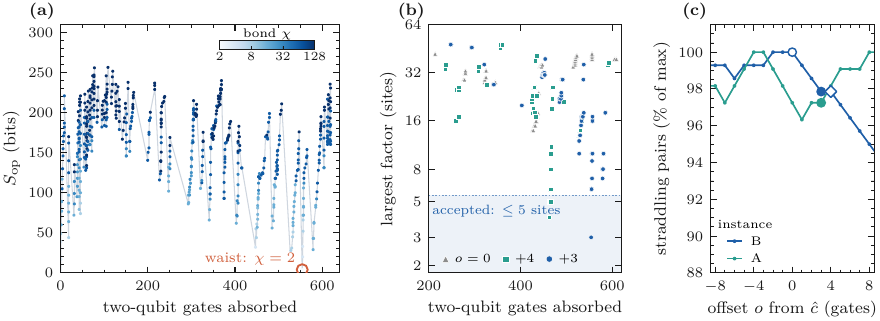}
\caption{A waist in data (instance B, block~0). (a) $\Sop$ of every checkpoint with $\chi\le128$ kept by the hunt started at $o=+3$ (a development run that kept more checkpoints than the procedure's $\chi\le16$; a replay with the final settings reached the same waist), coloured by $\chi$. The waist, after 554 absorbed gates, is ringed: $\chi=2$, $\Sop=4.0$ bits. (b) Largest factor of every checkpoint with $\chi\le16$ beyond 200 absorbed gates (all factorised here) for hunts started at $o=0$, $+4$ and $+3$. The shaded region is the acceptance limit of step 4 (at most 5 sites). (c) Number of CZ mirror pairs that straddle the starting cut, relative to its maximum, as the cut moves by $o$ gates from the estimate $\hat c$, for block~0 of A and B. Markers: the start that produced the solving waist (filled), a waist whose reduced circuit was not solved (diamond), no accepted waist (open). (a,b): single GPU runs.}
\label{fig:waist}
\end{figure*}

\paragraph*{Anatomy of a waist.}
Figure~\ref{fig:waist}(a) follows the hunt on block~0 of B started at $o=+3$. For about 500 gates the MPO fluctuates through partial collapses, with $\Sop$ around 170 bits at the kept checkpoints. Some of them reach low $\chi$: a checkpoint at 528 gates has $\chi=2$, but its largest factor spans 10 sites. After 554 gates the MPO reaches the waist: $\chi=2$, 41 of the 47 chain cuts have rank one, the other six carry $\Sop=4.0$ bits (four 1-bit cuts, two below 0.02 bits), and no factor has more than 3 sites. The next checkpoint already has $\chi=4$ ($\Sop=20$ bits), and in this development run, not stopped at half the cap, $\chi$ reaches the cap of 4096 at 638 gates (51\,min on one NVIDIA RTX PRO 6000 GPU). The waist is a single checkpoint of this hunt. This is consistent with the existence condition of Sec.~\ref{sec:theory}. Inside the block, sweeping, masking and the permutation let partners cancel only once whole patches are absorbed. When the absorbed gates cover the block, $\Sop$ falls to that of the residual and a few uncancelled edge gates. Beyond the block, uncancelled gates make $\chi$ grow.

The 554 absorbed gates include both ends of all 156 CZ pairs of block~0, as well as 25 gates before its first pair and 47 unpaired gates after its last; no paired gate of block~1 is absorbed (Fig.~\ref{fig:circuit}a), so every paired gate of block~1 remains in the reduced circuit (Fig.~\ref{fig:circuit}c).

\paragraph*{Factorisation and the permutation.}
The waist factorises into 37 one-qubit, 4 two-qubit and 1 three-qubit gates, with a reassembly error of $1.4\times10^{-7}$. The same absorbed gates, read in the wire order in which a different run ended, give $\Sop=166.5$ bits and a single 41-site factor. The content is the same and only the wire order differs, as Eq.~\eqref{eq:frame} predicts. The net permutation of the absorbed gates consists of 24 disjoint transpositions, as a single layer of disjoint SWAPs would produce (Fig.~\ref{fig:circuit}b). The waist's permutation is read from the operator, and it equals the structure finder's gate-level estimate.

\paragraph*{Excision and solution.}
Excision replaces the 554 absorbed gates by the 42 factors. After the factors are written as gates and consolidated, the circuit has 753 two-qubit gates instead of 1294 (740 untouched and 13 from the factors). All 199 pending gates of the hunt region match their originals (phase-invariant overlap above $1-10^{-5}$, complex128). Block~1 is then cancelled by two-sided absorption from its centre in the reduced circuit. On one GPU, with absorption stopped at 30 remaining gates, the readout ranked the known peak first at $w_1/w_2=9.4$ (54\,min). An end-to-end run of the program on B, from the hunt to the readout, took 98\,min on one GPU (its hunt stopped after 41\,min, when $\chi$ reached 2048) and also ranked the peak first ($w_1/w_2=9.5$). One GPU run on the unreduced circuit, from the same centre and with the same settings, stopped progressing at 721 of 1294 gates, meaning that successive unswap cycles absorbed no further gates.

Instance A needed a hand choice (Table~\ref{tab:starts}). Its deepest accepted waist ($\chi=4$, largest factor 5 sites, after 521 gates; chosen by hand after the 481 waist failed) gives a reduced circuit of 1097 gates. Of these, 749 are untouched and 348 come from writing the factors as gates, most of them from the 5-site factor. The reduced circuit was solved at $w_1/w_2=8.5$ in 35\,min on one GPU.

\paragraph*{Blind evaluation.}
The released program (\texttt{solutions/\allowbreak level-3b} of Ref.~\cite{hqpSolutions}) was run without human intervention and evaluated through the challenge, as an entry to its third level, which asks for a solver for this circuit class, on instances of the same class drawn at random from a pool generated in advance by the designers and withheld from participants. Their peaks were supplied to the challenge's validators (the nodes that run submissions). The limit was four hours on one RTX PRO 6000 GPU. The challenge reported success or failure for each instance. Neither the instances nor their peaks were released to participants. With its settings fixed beforehand, the program recovered all three peaks.

\subsection{Choice of the starting cut}
\label{sec:cut}

\begin{table}[t]
\caption{Hunts on block~0 with the final settings (except row A: factor limit first 4, 521 waist chosen by hand), by offset $o$ of the starting cut from the centre estimate $\hat c$ (single GPU runs, routing seed 123). $\chi$: bond dimension of the waist; $k$: size of its largest factor (sites). ``Not solved'': the solve of the reduced circuit stopped progressing.}
\label{tab:starts}
\begin{ruledtabular}
\begin{tabular}{lcp{5.9cm}}
instance & $o$ & outcome \\
\hline
B & 0 & no accepted waist (smallest largest factor 14 sites) \\
B & $+3$ & waist at 554 gates, $\chi=2$, $k=3$; solved \\
B & $+4$ & waist at 463 gates, $\chi=2$, $k=4$; not solved \\
A & $+3$ & waists at 473, 481, 521 gates ($\chi\le4$, $k\le5$); 481 (deepest with $k_{\max}=4$, the limit then) not solved (453 of 889 gates); limit raised to 5, 521 solved; 473 not tried \\
\end{tabular}
\end{ruledtabular}
\end{table}

The estimate $\hat c$ is the mean position of mirror-pair midpoints in the structure finder's own gate numbering, and it need not coincide with the cut from which the two fronts meet partners in step. Table~\ref{tab:starts} lists every hunt on block~0 that used the final settings (row A as noted in its caption; B at $o=+3$ was repeated, with the same waist). On B, $o=0$ was tried first and gave no accepted waist, $o=+3$ gave the waist used above, and $o=+4$ gave a shallower waist whose reduced circuit was not solved. On A, $o=+3$ gave a solving waist once the factor limit $k_{\max}$ was raised from 4 to 5 and the 521 waist was chosen by hand (Table~\ref{tab:starts}). The ladder was fixed from these runs, which is why it starts at $+3$. The released program continues with other offsets on both blocks and with repeats of the first offsets at a cutoff changed by 2\%, in case small numerical changes alter the outcome, as a change of routing seed does (see below). Apart from the hunts in Table~\ref{tab:starts}, no offsets were tried on A and B with the final settings. Some earlier hunts with other settings gave no usable waist from $o=+3$ (other hunt regions or unswap thresholds) or on block~1 of B (four of four tries).

Two explanations of the offset dependence are possible: the outcome depends on the cut itself, or it varies from run to run. We tested the first with a static statistic. For cuts within $\pm8$ gates of $\hat c$ we counted the CZ mirror pairs that straddle the cut (Fig.~\ref{fig:waist}c). The count, in the gate order the absorption code cuts, varies by only 5\% on B (133--140 pairs) and 4\% on A (105--109), and it does not single out the cut that worked: on B the largest counts lie near the failed $o=0$ and $+3$ ties with $+4$, and on A $+3$ lies near the minimum. The pair geometry thus defines a broad region of comparable cuts. Run-to-run variation is also substantial. On a copy of B with its qubits randomly permuted the routing seed alone changed how far a hunt from the same cut got, from about 95 to about 450 gates. With one run per offset the two effects cannot be separated. Sec.~\ref{sec:discussion} specifies the measurement that can.

\section{Discussion}
\label{sec:discussion}

\paragraph*{What the waist adds.}
At a single identity block, the central MPO of Kremer and Dupuis already approaches a permuted identity. The waist makes that object explicit. In the wire order unswapping selects, it is a product of few-qubit factors [Eq.~\eqref{eq:factorised}], and it can be written back as a shorter circuit (Proposition~\ref{prop:reduced}). This form of circuit compression~\cite{gibbs2025deep} removes a block by cancellation in the operator, one block at a time, and reduces a two-block circuit to the single-block case. An independent solution to the same level, by a participant under the pseudonym ``Charlie'' (\texttt{solutions/level-3a} of Ref.~\cite{hqpSolutions}), also excises blocks: it measures each block's residual by two-sided absorption and replaces the block by its relabelling and that residual. The waist instead reads the permutation and the factors from a single checkpoint.

\paragraph*{Limitations.}
Apart from the blind evaluations and repeats of B at $o=+3$, each result comes from a single run, and the parameters were fitted on the two instances, all from one generator family. The factor limit was raised from 4 to 5, and the solving waist chosen by hand, after a failed solve on A. We excised one block per circuit, block~1 of B gave no waist, and we have no data on scaling with qubit number or depth. Outcomes also changed with the starting cut and between runs (Sec.~\ref{sec:cut}). The couple removal is approximate and specific to this generator, and the starting cut is a gate-level estimate.

\paragraph*{Measurements needed.}
Scanning the starting offset over $o=-8,\dots,+8$ on A and B with three routing seeds per offset, and repeating the solving configuration with only the thread count and GPU model changed, would separate the two effects and turn these single runs into rates, at a cost of about 100 GPU-hours; we leave this to future work.

\paragraph*{Outlook.}
Peaked circuits remain a candidate for a verifiable test of quantum advantage, but for instances of the challenge's generator the two-block construction can be broken, mainly at the operator level. A hardened construction will need to keep the absorbed operator from passing through a low-bond, factorised checkpoint. The protocol used here (withheld instances and peaks, no human in the loop) is one other hardness claims could also be tested against.

\begin{acknowledgments}
We thank the authors of Ref.~\cite{gharibyan2025heuristic} for publishing their circuits and supplying the challenge instances, and D.~Kremer and N.~Dupuis for their implementation.
\end{acknowledgments}

\vspace{0.1\baselineskip}
\section*{Authors' declaration}
A.G. developed the method and directed the work, which was carried out with an agentic AI research system built on Anthropic's Claude models: AI agents wrote and ran the software and computations, drafted the text and figures, and critically reviewed the manuscript, with A.G. checking every result. B.W. helps run the challenge of Ref.~\cite{hqpChallenge} and contributed context and framing. He had no part in developing the method or the evaluated program. B.W. is a co-founder of qBitTensor Labs, which operates the challenge and one of its validators, and of Quantum Rings Inc., and has a financial interest in both. A.G. is the founder of Quantum Advantage LLC. A.G. is employed by Moderna, Inc., and this work was carried out independently of that employment. Moderna had no role in the work, did not fund it, and has not reviewed or endorsed this paper. The blind evaluation of A.G.\kern0pt's program was completed before the authors' collaboration.

\section*{Data and code availability}
The P9 CPU solver of Appendix~\ref{app:engine} is public~\cite{galda2026solver}. The program evaluated in Sec.~\ref{sec:b48} is released as \texttt{solutions/level-3b} of Ref.~\cite{hqpSolutions}. Instances A and B are public sample circuits of the Enigma Hardening Quantum Proof challenge~\cite{enigmaHQP}, and P9 is the 1917-gate circuit of Refs.~\cite{gharibyan2025heuristic,qat106}. Simulations used quimb~\cite{gray2018quimb} and Qiskit~\cite{javadi2024qiskit}. Checkpoint data and scripts for Figs.~\ref{fig:circuit} and~\ref{fig:waist} are available from the authors on request.

\bibliography{refs}

@misc{aaronson2024peaked,
  author  = {Aaronson, Scott and Zhang, Yuxuan},
  title   = {On verifiable quantum advantage with peaked circuit sampling},
  year    = {2024},
  eprint  = {2404.14493},
  archivePrefix = {arXiv},
  primaryClass  = {quant-ph}
}

@misc{zhang2025complexity,
  author  = {Zhang, Yuxuan},
  title   = {Complexity and hardness of random peaked circuits},
  year    = {2025},
  eprint  = {2510.00132},
  archivePrefix = {arXiv},
  primaryClass  = {quant-ph}
}

@article{google2025echoes,
  author  = {{Google Quantum AI and Collaborators}},
  title   = {Observation of constructive interference at the edge of quantum ergodicity},
  journal = {Nature},
  volume  = {646},
  pages   = {825--830},
  year    = {2025},
  doi     = {10.1038/s41586-025-09526-6}
}

@misc{gharibyan2026otoc,
  author  = {Gharibyan, Hrant and Hariprakash, Siddharth and Sherman, Nicholas E. and Lin, Cheng-Ju and Karapetyan, Hovnatan and Mullath, Mohammed Zuhair and Broers, Lukas and Yunoki, Seiji and Tepanyan, Hayk},
  title   = {Heuristic quantum advantage from the butterfly effect: {OTOCs} of charge-conserving circuits on a trapped-ion processor},
  year    = {2026},
  eprint  = {2612.10163},
  archivePrefix = {arXiv},
  primaryClass  = {quant-ph}
}

@misc{gharibyan2025heuristic,
  author  = {Gharibyan, Hrant and Mullath, Mohammed Zuhair and Sherman, Nicholas E. and Su, Vincent P. and Tepanyan, Hayk and Zhang, Yuxuan},
  title   = {Heuristic quantum advantage with peaked circuits},
  year    = {2025},
  eprint  = {2510.25838},
  archivePrefix = {arXiv},
  primaryClass  = {quant-ph}
}

@misc{kremer2026peaked,
  author  = {Kremer, David and Dupuis, Nicolas},
  title   = {Efficient classical simulation of heuristic peaked quantum circuits},
  year    = {2026},
  eprint  = {2604.21908},
  archivePrefix = {arXiv},
  primaryClass  = {quant-ph}
}

@misc{kremer2026code,
  author       = {Kremer, David},
  title        = {peaked-circuit-simulation},
  howpublished = {\url{https://github.com/d-kremer/peaked-circuit-simulation}},
  note         = {commit 9a77ed8; {Apache-2.0}},
  year         = {2026}
}

@inproceedings{bravyi2024peakedshallow,
  author    = {Bravyi, Sergey and Gosset, David and Liu, Yinchen},
  title     = {Classical simulation of peaked shallow quantum circuits},
  booktitle = {Proceedings of the 56th Annual ACM Symposium on Theory of Computing (STOC)},
  pages     = {561--572},
  year      = {2024},
  doi       = {10.1145/3618260.3649638}
}

@misc{udalov2025quasirandom,
  author  = {Udalov, O. G.},
  title   = {A method for constructing quasi-random peaked quantum circuits},
  year    = {2025},
  eprint  = {2508.07491},
  archivePrefix = {arXiv},
  primaryClass  = {quant-ph}
}

@article{gibbs2025deep,
  author  = {Gibbs, Joe and Cincio, Lukasz},
  title   = {Deep circuit compression for quantum dynamics via tensor networks},
  journal = {Quantum},
  volume  = {9},
  pages   = {1789},
  year    = {2025},
  doi     = {10.22331/q-2025-07-09-1789}
}

@misc{enigmaHQP,
  author       = {{BlueQubit} and {qBitTensor Labs}},
  title        = {{Hardening Quantum Proof} challenge ({Enigma}, {Bittensor} subnet 63): sample circuits},
  howpublished = {\url{https://github.com/qbittensor-labs/enigma}},
  note         = {commit 6863ee2; {MIT}},
  year         = {2026}
}

@misc{qat106,
  author       = {Kremer, D.},
  title        = {{MPO + Unswapping for peaked\_\hspace{0pt}circuit\_\hspace{0pt}P9\_\hspace{0pt}Hqap\_\hspace{0pt}56x1917}},
  howpublished = {Quantum Advantage Tracker issue \#106, \url{https://github.com/quantum-advantage-tracker/quantum-advantage-tracker.github.io/issues/106}},
  year         = {2026}
}

@inproceedings{li2019sabre,
  author  = {Li, Gushu and Ding, Yufei and Xie, Yuan},
  title   = {Tackling the qubit mapping problem for {NISQ}-era quantum devices},
  booktitle = {Proceedings of the Twenty-Fourth International Conference on Architectural Support for Programming Languages and Operating Systems (ASPLOS)},
  pages   = {1001--1014},
  year    = {2019},
  doi     = {10.1145/3297858.3304023}
}

@article{schollwoeck2011dmrg,
  author  = {Schollw{\"o}ck, Ulrich},
  title   = {The density-matrix renormalization group in the age of matrix product states},
  journal = {Annals of Physics},
  volume  = {326},
  pages   = {96--192},
  year    = {2011},
  doi     = {10.1016/j.aop.2010.09.012}
}

@article{vidal2003efficient,
  author  = {Vidal, Guifr{\'e}},
  title   = {Efficient classical simulation of slightly entangled quantum computations},
  journal = {Physical Review Letters},
  volume  = {91},
  pages   = {147902},
  year    = {2003},
  doi     = {10.1103/PhysRevLett.91.147902}
}

@article{zanardi2001entangling,
  author  = {Zanardi, Paolo},
  title   = {Entanglement of quantum evolutions},
  journal = {Physical Review A},
  volume  = {63},
  pages   = {040304},
  year    = {2001},
  doi     = {10.1103/PhysRevA.63.040304}
}

@article{prosen2007operator,
  author  = {Prosen, Toma{\v z} and Pi{\v z}orn, Iztok},
  title   = {Operator space entanglement entropy in a transverse {I}sing chain},
  journal = {Physical Review A},
  volume  = {76},
  pages   = {032316},
  year    = {2007},
  doi     = {10.1103/PhysRevA.76.032316}
}

@article{zhou2020limits,
  author  = {Zhou, Yiqing and Stoudenmire, E. Miles and Waintal, Xavier},
  title   = {What limits the simulation of quantum computers?},
  journal = {Physical Review X},
  volume  = {10},
  pages   = {041038},
  year    = {2020},
  doi     = {10.1103/PhysRevX.10.041038}
}

@article{gray2018quimb,
  author  = {Gray, Johnnie},
  title   = {quimb: A python package for quantum information and many-body calculations},
  journal = {Journal of Open Source Software},
  volume  = {3},
  number  = {29},
  pages   = {819},
  year    = {2018},
  doi     = {10.21105/joss.00819}
}

@misc{javadi2024qiskit,
  author  = {Javadi-Abhari, Ali and Treinish, Matthew and Krsulich, Kevin and Wood, Christopher J. and Lishman, Jake and Gacon, Julien and Martiel, Simon and Nation, Paul D. and Bishop, Lev S. and Cross, Andrew W. and Johnson, Blake R. and Gambetta, Jay M.},
  title   = {Quantum computing with {Q}iskit},
  year    = {2024},
  eprint  = {2405.08810},
  archivePrefix = {arXiv},
  primaryClass  = {quant-ph}
}

@article{higham1986polar,
  author  = {Higham, Nicholas J.},
  title   = {Computing the polar decomposition---with applications},
  journal = {SIAM Journal on Scientific and Statistical Computing},
  volume  = {7},
  number  = {4},
  pages   = {1160--1174},
  year    = {1986},
  doi     = {10.1137/0907079}
}

@article{tindall2024kicked,
  author  = {Tindall, Joseph and Fishman, Matthew and Stoudenmire, E. Miles and Sels, Dries},
  title   = {Efficient tensor network simulation of {IBM}'s {E}agle kicked {I}sing experiment},
  journal = {PRX Quantum},
  volume  = {5},
  pages   = {010308},
  year    = {2024},
  doi     = {10.1103/PRXQuantum.5.010308}
}

@article{nielsen2003operator,
  author  = {Nielsen, Michael A. and Dawson, Christopher M. and Dodd, Jennifer L. and Gilchrist, Alexei and Mortimer, Duncan and Osborne, Tobias J. and Bremner, Michael J. and Harrow, Aram W. and Hines, Andrew},
  title   = {Quantum dynamics as a physical resource},
  journal = {Physical Review A},
  volume  = {67},
  pages   = {052301},
  year    = {2003},
  doi     = {10.1103/PhysRevA.67.052301}
}

@misc{galda2026solver,
  author       = {Galda, Alexey},
  title        = {peaked-mpo-solver: {A} {CPU} implementation of {MPO} unswapping for peaked circuits},
  howpublished = {\url{https://github.com/alexgalda-m/peaked-mpo-solver}},
  note         = {commit 47c8057; {Apache-2.0}},
  year         = {2026}
}

@article{janzing2003identity,
  author  = {Janzing, Dominik and Wocjan, Pawel and Beth, Thomas},
  title   = {``{N}on-identity-check'' is {QMA}-complete},
  journal = {International Journal of Quantum Information},
  volume  = {3},
  pages   = {463--473},
  year    = {2005},
  doi     = {10.1142/S0219749905001067}
}

@article{burgholzer2021advanced,
  author  = {Burgholzer, Lukas and Wille, Robert},
  title   = {Advanced equivalence checking for quantum circuits},
  journal = {IEEE Transactions on Computer-Aided Design of Integrated Circuits and Systems},
  volume  = {40},
  number  = {9},
  pages   = {1810--1824},
  year    = {2021},
  doi     = {10.1109/TCAD.2020.3032630}
}

@misc{jonay2018coarse,
  author  = {Jonay, Cheryne and Huse, David A. and Nahum, Adam},
  title   = {Coarse-grained dynamics of operator and state entanglement},
  year    = {2018},
  eprint  = {1803.00089},
  archivePrefix = {arXiv},
  primaryClass  = {cond-mat.stat-mech}
}

@article{duncan2020graph,
  author  = {Duncan, Ross and Kissinger, Aleks and Perdrix, Simon and van de Wetering, John},
  title   = {Graph-theoretic simplification of quantum circuits with the {ZX}-calculus},
  journal = {Quantum},
  volume  = {4},
  pages   = {279},
  year    = {2020},
  doi     = {10.22331/q-2020-06-04-279}
}

@misc{ji2009nonidentity,
  author  = {Ji, Zhengfeng and Wu, Xiaodi},
  title   = {Non-identity check remains {QMA}-complete for short circuits},
  year    = {2009},
  eprint  = {0906.5416},
  archivePrefix = {arXiv},
  primaryClass  = {quant-ph}
}

@misc{qat153,
  author       = {Galda, Alexey},
  title        = {{MPO} + unswapping on a laptop {CPU} for {peaked\_\hspace{0pt}circuit\_\hspace{0pt}P9\_\hspace{0pt}Hqap\_\hspace{0pt}56x1917}},
  howpublished = {Quantum Advantage Tracker issue \#153, \url{https://github.com/quantum-advantage-tracker/quantum-advantage-tracker.github.io/issues/153}},
  year         = {2026}
}

@misc{hqpChallenge,
  author       = {{BlueQubit} and {qBitTensor Labs}},
  title        = {{Hardening Quantum Proof} challenge ({Enigma}, {Bittensor} subnet 63)},
  howpublished = {\url{https://www.qbittensorlabs.com/enigma/challenges/peaked-circuits}},
  year         = {2026}
}

@misc{hqpSolutions,
  author       = {{qBitTensor Labs}},
  title        = {{Hardening Quantum Proof}: winning solutions},
  howpublished = {\url{https://github.com/qbittensor-labs/hqp-solutions}},
  note         = {commit dc9676d; {AGPL-3.0}},
  year         = {2026}
}

@article{preskill2018nisq,
  author  = {Preskill, John},
  title   = {Quantum Computing in the {NISQ} era and beyond},
  journal = {Quantum},
  volume  = {2},
  pages   = {79},
  year    = {2018},
  doi     = {10.22331/q-2018-08-06-79}
}

@article{arute2019supremacy,
  author  = {Arute, Frank and others},
  title   = {Quantum supremacy using a programmable superconducting processor},
  journal = {Nature},
  volume  = {574},
  pages   = {505--510},
  year    = {2019},
  doi     = {10.1038/s41586-019-1666-5}
}

@article{zhong2020advantage,
  author  = {Zhong, Han-Sen and others},
  title   = {Quantum computational advantage using photons},
  journal = {Science},
  volume  = {370},
  pages   = {1460--1463},
  year    = {2020},
  doi     = {10.1126/science.abe8770}
}

@article{kim2023utility,
  author  = {Kim, Youngseok and others},
  title   = {Evidence for the utility of quantum computing before fault tolerance},
  journal = {Nature},
  volume  = {618},
  pages   = {500--505},
  year    = {2023},
  doi     = {10.1038/s41586-023-06096-3}
}

@article{pan2022sycamore,
  author  = {Pan, Feng and Chen, Keyang and Zhang, Pan},
  title   = {Solving the sampling problem of the {S}ycamore quantum circuits},
  journal = {Physical Review Letters},
  volume  = {129},
  pages   = {090502},
  year    = {2022},
  doi     = {10.1103/PhysRevLett.129.090502}
}

@misc{wold2025sycamore,
  author       = {Wold, Bob and Kasirajan, Venkateswaran},
  title        = {Revisiting Quantum Supremacy: Simulating {S}ycamore-Class Circuits Using Hybrid {CPU/GPU} {HPC} Workloads},
  year         = {2025},
  eprint       = {2512.07311},
  archivePrefix = {arXiv},
  primaryClass  = {quant-ph}
}

@article{oh2024gbs,
  author  = {Oh, Changhun and Liu, Minzhao and Alexeev, Yuri and Fefferman, Bill and Jiang, Liang},
  title   = {Classical algorithm for simulating experimental {G}aussian boson sampling},
  journal = {Nature Physics},
  volume  = {20},
  pages   = {1461--1468},
  year    = {2024},
  doi     = {10.1038/s41567-024-02535-8}
}

@article{begusic2024converged,
  author  = {Begu{\v{s}}i{\'c}, Tomislav and Gray, Johnnie and Chan, Garnet Kin-Lic},
  title   = {Fast and converged classical simulations of evidence for the utility of quantum computing before fault tolerance},
  journal = {Science Advances},
  volume  = {10},
  pages   = {eadk4321},
  year    = {2024},
  doi     = {10.1126/sciadv.adk4321}
}

\appendix

\section{Implementations}
\label{app:engine}

The 48-qubit hunts and solves use our port of the absorption loop of the reference implementation~\cite{kremer2026peaked,kremer2026code}. It keeps the routing relabelling of both sides through every re-routing, saves complete checkpoints and counts absorbed gates separately from routing SWAPs. Absorption uses complex64 with a GPU SVD (cuSOLVER); the CPU fallback (LAPACK) and readout use complex128. The CPU solver peaked-mpo-solver~\cite{galda2026solver} implements the algorithm of Ref.~\cite{kremer2026peaked} and solves P9 in 12--22\,min on a laptop CPU~\cite{qat153}.

\end{document}